\documentclass[aps,pra,twocolumn,superscriptaddress,longbibliography]{revtex4-2}

\usepackage[english]{babel}
\usepackage{amsmath}
\usepackage{graphicx}
\usepackage{bm}
\usepackage{appendix}
\usepackage{comment}

\usepackage{xcolor}
\definecolor{teal}{HTML}{008080}

\usepackage[
    colorlinks=true,
    citecolor=teal,
    linkcolor=teal,
    urlcolor=teal
]{hyperref}

\usepackage{subcaption}
\usepackage[normalem]{ulem}

\newcommand{\op}[1]{\hat{#1}}
\newcommand{\trace}[1]{\mbox{Tr}\big[#1\big]}
\newcommand{\bts}[1]{\bm{#1}}
\newcommand{\ket}[1]{|#1\rangle}
\newcommand{\bra}[1]{\langle#1|}
\newcommand{\braket}[3]{\langle#1|#2|#3\rangle}
\newcommand{\overlap}[2]{\langle#1|#2\rangle}
\newcommand{\mysection}[1]{\paragraph{#1 --}}
\newcommand{\noise}[2]{\mathcal{N}_{#1}\big[ #2 \big]}

\newcommand{\egs}{E_{\mathrm{gs}}}
\newcommand{\eref}{E_{\mathrm{ref}}}
\newcommand{\etal}{{\it{et al}}}
\newcommand{\nqubit}{{n_{\mathrm{qubit}}}}
\newcommand{\device}[1]{\texttt{ibm\_#1}}

\newcommand{\uchicago}{Department of Chemistry, University of Chicago, Chicago, IL 60637, USA}
\newcommand{\pritzker}{Pritzker School of Molecular Engineering, University of Chicago, Chicago, IL 60637, USA}
\newcommand{\ibmykt}{IBM Research, Yorktown Heights, NY 10598, USA}
\newcommand{\ibmsvl}{IBM Research, San Jose, CA 95141, USA}
\newcommand{\ibmtrl}{IBM Research, Tokyo, Japan}
\newcommand{\jsr}{JSR Corporation, Kanagawa, Japan}

\begin{document}

\title{Circuit-dependent noise induces a non-variational bias \\ in energy
estimation on quantum computers}

\author{Dustin R. Broderick} \affiliation{\uchicago}

\author{Qiaohong Wang} \affiliation{\pritzker}

\author{Kevin J. Sung} \affiliation{\ibmykt}

\author{Gavin O. Jones} \affiliation{\ibmykt}

\author{Yukio Kawashima} \affiliation{\ibmtrl}

\author{Yu-ya Ohnishi} \affiliation{\jsr}

\author{Tanvi Gujarati} \affiliation{\ibmsvl}

\author{Matthew R. Hermes} \affiliation{\uchicago}

\author{Laura Gagliardi} \affiliation{\uchicago} \affiliation{\pritzker}

\author{Mario Motta} \email[Contact author: ]{mario.motta@ibm.com}
\affiliation{\ibmykt}

\date{\today}

\begin{abstract}
Expectation-value-based quantum algorithms often rely on the variational
principle, which bounds the energy of any quantum state from below by the
ground-state energy. When a Hamiltonian is measured term by term with different
circuits, circuit-dependent noise can break this bound. Using noise models and
a superconducting quantum processor, we show that the resulting non-variational
bias is controlled by the inhomogeneity of the noise across measurement
circuits, that circuit optimization can amplify it, and that error mitigation
can amplify it.
\end{abstract}

\maketitle

Many-electron systems in molecules and solids exhibit some of the most
surprising and consequential phenomena in physics and chemistry. The rich
manifestations of the interplay between electron kinetic energy and Coulomb
interactions include chemical bonding, electronic correlation, catalysis,
metal-insulator transitions, and
superconductivity~\cite{biz2021strongly,gaggioli2019beyond,pellegrini2024ab,dagotto2005complexity,li2019electronic}.
Electronic structure (ES) theory seeks to predict the properties of molecules
and materials from the wavefunctions of their constituting electrons and has
been a long-standing and continually evolving field, recently invigorated by
the availability of quantum processing units (QPUs) capable of performing
computations on a limited
scale~\cite{jiang2025unbiasing,zhang2025quantum,motta2024subspace,mazzola2024quantum,
bidart2026quantum, cerezo2021variational, cao2019quantum, Endo2021hybrid}.
Within the Born-Oppenheimer approximation, these wavefunctions are obtained as
solutions of the time-independent Schr\"{o}dinger equation, $\op{H} \ket{\Psi}
= \egs \ket{\Psi}$, which can be approximated using quantum-computing
algorithms with a favorable accuracy-cost
tradeoff~\cite{lee2023evaluating,chan2024spiers,chen2026framework} on projected
fault-tolerant
QPUs~\cite{elfving2020will,goings2022reliably,yoshioka2024hunting}.

On pre-fault-tolerant QPUs, two broad classes of algorithms have been proposed
and demonstrated:
sample-based~\cite{kanno2026quantum,robledo2025chemistry,yu2025quantum,piccinelli2025quantum}
and
expectation-value-based~\cite{peruzzo2014variational,mcclean2017hybrid,parrish2019quantum}.
The former use QPUs to draw measurement outcomes and classical high-performance
computing (HPC) resources to define a computational subspace based on the
sampled measurement outcomes and solve the Schr\"{o}dinger equation in the
subspace~\cite{robledo2025chemistry}, and their ES demonstrations have employed
up to 94 qubits and 5,609 two-qubit
gates~\cite{merz2026crossing,shirakawa2026closed}. The latter have many
desirable features, (i) they do not require that the solution to the
Schr\"{o}dinger equation be sparse, (ii) they often have less reliance on
classical HPC, and (iii) they can directly estimate operators and matrix
elements. However, ES methods require adequate statistical sampling and are
highly susceptible to quantum noise, so their applications have remained
limited to 16 qubits~\cite{huggins2022unbiasing} and circuits of a few tens of
gates~\cite{motta2022emerging,zhao2023orbital}. Understanding the factors that
limit the accuracy of expectation-value-based algorithms is therefore important
for scaling them to larger proof-of-principle demonstrations and eventually
quantitative scientific computation. Here we identify one such factor, which is
specific to the way energies are estimated in these algorithms, and study it on
circuits up to 72 qubits.

\mysection{Variationality} Several prominent expectation-value-based algorithms
rely on the variational principle,
\begin{equation}
\trace{ \op{H} \op{\rho} } \geq E_{\mathrm{gs}} \;,
\label{eq:variational_principle}
\end{equation}
where $\op{H}$ is the Hamiltonian of interest, $E_{\mathrm{gs}}$ is its lowest
eigenvalue, and $\op{\rho}$ is any density operator (i.e. quantum-mechanical
state). Eq.~\eqref{eq:variational_principle} underpins, for example: (i) the
variational quantum eigensolver
(VQE)~\cite{peruzzo2014variational,mcclean2016theory,zhao2023orbital}, where a
set of free parameters $\bts{\theta}$ is optimized to minimize the variational
energy $E(\bts{\theta}) = \langle \Psi(\bts{\theta}) | \op{H} |
\Psi(\bts{\theta}) \rangle$, estimated on a QPU from measurements of the
Hamiltonian terms, and (ii) quantum subspace methods
(QSMs)~\cite{motta2024subspace}, where a linear combination $\sum_a c_a
\ket{\varphi_a}$ of basis vectors $\ket{\varphi_a}$ is obtained by solving the
generalized eigenvalue equation
\begin{equation}
\sum_b \braket{ \varphi_a }{ \op{H} }{ \varphi_b } \, c_b = E \sum_b \overlap{ \varphi_a }{ \varphi_b } \, c_b
\;,
\end{equation}
where the Hamiltonian and overlap matrix elements are estimated on a QPU.

A known challenge in the implementation of these algorithms on
pre-fault-tolerant devices is that measured expectation values are affected by
(i) statistical uncertainties, due to the sampling-based nature of quantum
measurements and the collection of a limited number of measurement outcomes or
``shots'', and (ii) biases, stemming from decoherence and imperfect
implementation of quantum operations or ``noise''. In many practical
situations, noise biases energy estimates upward, so that they continue to
satisfy Eq.~\eqref{eq:variational_principle}, in accordance with the intuition
that noise perturbs a state $\op{\rho}$ producing another state
$\noise{}{\op{\rho}}$ for which Eq.~\eqref{eq:variational_principle} holds.

\mysection{Fragility of variationality} A surprising consequence of noise is
that measurements may yield non-variational expectation values, seemingly in
contradiction with Eq.~\eqref{eq:variational_principle}. In practical
electronic structure calculations, the Hamiltonian is decomposed into terms and
its expectation value is evaluated term by term using different quantum
circuits; different quantum circuits may be subjected to different noise
channels; and the corresponding contributions to the expectation value of the
Hamiltonian may not sum to a quantity for which
Eq.~\eqref{eq:variational_principle} holds. More specifically, the Hamiltonian
is decomposed into individually measurable
terms~\cite{mcclean2016theory,huggins2021efficient},
\begin{equation}
\op{H} = \sum_k \op{h}_k = \sum_k \op{U}^\dagger_k \op{D}_k \op{U}_k
\;,
\label{eq:decomposition}
\end{equation}
where $\op{U}_k$ is a unitary transformation that diagonalizes $\op{h}_k$ and
can be implemented by a quantum circuit at polynomial cost, and $\op{D}_k$ is a
diagonal operator whose expectation value is estimated by sampling bitstrings
$\bts{x}$ and averaging $d_k(\bts{x}) = \langle\bts{x}|\op{D}_k|\bts{x}\rangle$
over the resulting samples. Whereas in the absence of noise the measured energy
(\emph{i.e.} $\trace{H \rho}$ in Eq.~\eqref{eq:variational_principle}) has the
form
\begin{equation}
E
=
\sum_k \trace{ \op{D}_k \op{U}_k \op{\rho} \op{U}^\dagger_k }
\;,
\end{equation}
in the presence of noise each of the states $\op{U}_k \op{\rho}
\op{U}^\dagger_k$ is subjected to a specific noise channel, yielding a
perturbed state that we denote $\noise{k}{ \op{U}_k \op{\rho} \op{U}^\dagger_k
}$. Therefore,
\begin{equation}
E
= \sum_k \trace{ \op{h}_k \op{U}^\dagger_k \noise{k}{ \op{U}_k \op{\rho} \op{U}^\dagger_k } \op{U}_k }
\equiv \sum_k \trace{ \op{h}_k \op{\sigma}_k } \; .
\label{eq:estimator}
\end{equation}
Eq.~\eqref{eq:estimator} identifies a property of the noise that controls
variationality. We call the noise ``homogeneous'' over the decomposition
Eq.~\eqref{eq:decomposition}, if all terms are measured with respect to the
same effective state, $\op{\sigma}_k = \op{\sigma}$ for all $k$, and
``inhomogeneous'' otherwise. In the homogeneous case, $E = \trace{ \op{H}
\op{\sigma} }$ satisfies Eq.~\eqref{eq:variational_principle}. In the
inhomogeneous case, (i) writing $E = \trace{\op{H}\op{\sigma}} + \sum_k
\trace{\op{h}_k (\op{\sigma}_k - \op{\sigma})}$ for an arbitrary density
operator $\op{\sigma}$ and (ii) using $\trace{\op{h}_k (\op{\sigma}_k -
\op{\sigma})} \geq - \frac{w_k}{2} \| \op{\sigma}_k - \op{\sigma} \|_1$, where
$w_k$ is the spectral width (difference between largest and smallest
eigenvalue) of $\op{h}_k$ and $\| \cdot \|_1$ is the trace norm, yields
\begin{equation}
E \geq \egs - \Delta \;, \quad
\Delta = \min_{\op{\sigma}} \sum_k \frac{w_k}{2} \, \| \op{\sigma}_k - \op{\sigma} \|_1 \;.
\label{eq:bound}
\end{equation}
The maximal non-variational bias $\Delta$ is thus a quantitative measure of
noise inhomogeneity of a set of states $\op{\sigma}_k$, each state's
contribution weighted by the spread of the respective Hamiltonian terms; indeed
it vanishes for homogeneous noise. Conversely, a non-variational estimate $E <
\egs$ certifies that the noise is inhomogeneous, \emph{i.e.} that no density
operator reproduces all measured contributions $\trace{ \op{h}_k \op{\sigma}_k
}$.

For the ES problem, the spectral width $w_k$ can greatly exceed the energy
differences of chemical interest. For example, the leading Hamiltonian term for
water, as discussed below, has $w_k \sim 200 $~hartrees, five orders of
magnitude larger than the threshold for chemical accuracy $\sim
1.6$~millihartree. Eq.~\eqref{eq:bound} shows why noise inhomogeneity can be
particularly consequential in ES, where the estimated energy results from
multiple, large, and mutually canceling contributions.

\mysection{Relation with literature} Non-variational energy estimates have been
reported in the presence of insufficient numbers of
shots~\cite{oliv2022evaluating,butt2023simulating} and in the context of
quantum error mitigation. When reduced density matrices are reconstructed from
a finite number of samples, statistical fluctuations may cause the resulting
marginals to not correspond to a valid quantum state giving rise to the
$N$-representability problem~\cite{Rubin2018,Smart2019,GoogleHF2020}. Suchsland
\etal.~\cite{Suchsland2021algorithmicerror} identified violations of the
variational principle in error-mitigated VQE, while Karim
\etal~\cite{Karim2024low} have shown that virtual state distillation can
violate the variational bound depending on how the expectation values are
reconstructed. More generally, error mitigation methods produce estimators of
expectation values from the output of ``distorted'' noisy quantum circuits
rather than necessarily expectation values over density
operators~\cite{Takagi2022fundamental}. Let us consider Richardson
extrapolation as an example where an expectation value is approximated as
$E(\varphi^*) \sim \sum_k c_k E(\varphi_k) = \trace{\hat H \sum_k c_k
\rho(\varphi_k)}$ where $\{\varphi_k\}_k$ is a set of states where the noise
has been artificially boosted. Although this procedure prepares multiple
states, $\rho(\varphi_k)$, this does not guarantee that $\sum_k c_k \rho
(\varphi_k)$ is a valid density operator. Here we show that such violations
arise without error mitigation from inhomogeneity of the noise across the
circuits that measure different Hamiltonian terms, quantified by
Eq.~\eqref{eq:bound}. We demonstrate this mechanism on a superconducting QPU,
illustrate this effect with tunable noise, show that it can be induced by
circuit optimization, which makes measurement circuits shorter but unequal, and
show that error mitigation based on post-processing of samples can amplify it.

\begin{figure}[h!]
\includegraphics[width=0.93\columnwidth]{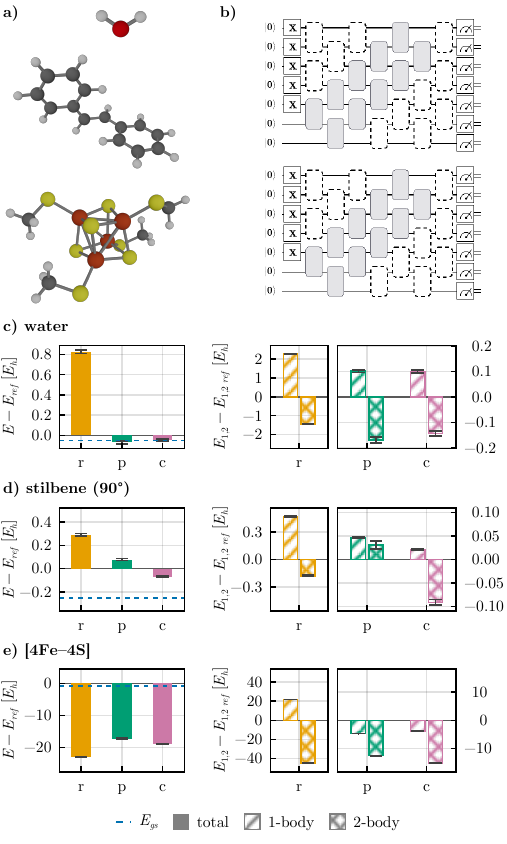}
\caption{
(a) Molecular geometries of water, stilbene, and [4Fe-4S] (top to bottom).
(b) Quantum circuits to prepare the states $\op{U}_k \ket{ \Psi_{\mathrm{RHF}} } \bra{ \Psi_{\mathrm{RHF}} } \op{U}^\dagger_k$ and measure bitstrings, illustrated for $M=7$ orbitals with two-qubit Givens rotations. Circuit optimization removes the Givens rotations indicated with dashed lines.
(c-e, left) Estimate of the expectation value for the ES Hamiltonian for water, stilbene, and [4Fe-4S] (top to bottom), over the RHF state from samples measured on the \device{boston} QPU with no error mitigation (yellow, r), post-selection over particle number (green, p), and configuration recovery (pink, c).
Energies are shown using $\eref = \braket{ \Psi_{\mathrm{RHF}} }{ \op{H} }{ \Psi_{\mathrm{RHF}} }$ as reference. The exact ground-state energy $\egs$ is represented as a blue dashed line.
$\egs$ was calculated using full configuration interaction and the complete active space method for water and stilbene, respectively, and the density matrix renormalization group estimate for $\egs$ was taken from Ref.~\cite{sharma2014low} for [4Fe-4S].
(c-e, right) Contributions to the deviation between the estimated and reference energy from the one-body and two-body parts of the Hamiltonian.}
\label{fig:qpu}
\end{figure}

\mysection{QPU calculations (settings)} An important question is whether
non-variational biases arise in realistic ES calculations performed on QPUs. We
investigate this question in Fig.~\ref{fig:qpu}, where we estimate the
expectation value of the ES Hamiltonian over the RHF (restricted Hartree-Fock)
state for water, stilbene, and the [4Fe-4S] iron-sulfur
cluster~\cite{johnson2005structure,sharma2014low}, sketched in
Fig.~\ref{fig:qpu}a. We employ active spaces ranging from $M=7$ spatial
orbitals for water ($\nqubit=14$) to $M=36$ for [4Fe-4S] ($\nqubit=72$).

To decompose the Hamiltonian into measurable terms,
Eq.~\eqref{eq:decomposition}, we use the double-factorization decomposition by
Huggins \etal.~\cite{motta2021low, huggins2021efficient}. This approach reduces
the number of Hamiltonian terms relative to Pauli string-based methods, which
allows us to measure expectation values for large systems such as [4Fe-4S]. In
this approach the diagonal operators $\hat D_k$ comprise a density operator
(one-body part) and multiple density-density interaction operators (two-body
part), and the unitary transformations $\hat U_k$ are orbital rotations. We
estimate the energy measuring each term separately: (i) we prepare the state
$\op{U}_k \op{\rho} \op{U}^\dagger_k$ by compiling the corresponding orbital
rotation into a quantum circuit containing up to $(2M - n_e) \times n_e$
two-qubit gates~\cite{ jiang2018quantum}, see Fig.~\ref{fig:qpu}b; (ii) we
measure all qubits, allocating shots across double-factorization terms $k$ to
minimize the total variance~\cite{huggins2021efficient}; (iii) each measurement
produces a bitstring $\bts{x}$ corresponding to a Slater determinant in the
measurement basis, whose contribution to the energy is a polynomial in the
entries of $\bts{x}$. Because the circuits conserve the number of electrons
with each spin, only quantum noise can produce bitstrings with incorrect number
of spin-up or spin-down electrons. We treat these bitstrings in two ways:
post-selection~\cite{huggins2021efficient}, which discards them, and
configuration recovery~\cite{robledo2025chemistry}, which randomly adds or
removes electrons to restore the correct particle number. In configuration
recovery, the probability of flipping a bit $x_{p\sigma}$ encoding the
occupation state of spin-orbital $(p\sigma)$ is determined from an estimate of
its average occupation $n_{p\sigma}$. For controlled experiments, we define
$n_{p\sigma}$ as the diagonal of the RHF one-body density matrix rotated into
the basis associated with each factorization term. Additional computational
details, along with a comparison between post-selection and configuration
recovery, are provided in the Supplemental Material~\cite{SM}.

\mysection{QPU calculations (results)} Results for water, stilbene, and the
[4Fe-4S] iron-sulfur cluster are shown in Fig.~\ref{fig:qpu}c-e, using samples
obtained from IBM's superconducting processor \device{boston} of the Heron r3
generation. Raw (i.e. non-error-mitigated) samples overestimate the reference
energy $\eref$ for water and stilbene, and underestimate $\eref$ for [4Fe-4S].
In all cases, deviations from $\eref$ are substantial, ranging from hundreds of
millihartrees for water and stilbene (whose circuits contain up to $40$ and
$198$ two-qubit gates, respectively) to tens of hartrees for [4Fe-4S] (up to
$972$ two-qubit gates). The [4Fe-4S] calculation represents an extreme regime
in which the sampled distribution is dominated by noise; we include it to show
that even with sufficient statistical sampling strongly non-variational
estimates can be obtained from raw samples alone, without any error mitigation.

Post-selection reduces the absolute deviation from $\eref$ for water and
stilbene compared to raw samples, but introduces a $-0.07 \pm 0.01$ hartree
bias ($-0.02$ hartrees below $\egs$) for water. Configuration recovery likewise
reduces the absolute deviation from $\eref$ compared to raw samples for all
three systems, lowers the stilbene energy below $\eref$, though not below
$\egs$, and amplifies the non-variational bias for [4Fe-4S]. As seen in
Fig.~\ref{fig:qpu}c-e (right panel), raw, post-selected, and
configuration-recovered samples tend to overestimate the one-body contribution
and underestimate the two-body contribution to the total energy, i.e.,
$E_{1,\mathrm{QPU}} > E_{1,\mathrm{ref}}$ and $E_{2,\mathrm{QPU}} <
E_{2,\mathrm{ref}}$. This is not universal with the post-selected samples for
stilbene and post-selected and configuration-recovered samples for [4Fe-4S]
having the same sign. These deviations partially cancel, resulting in smaller
biases in the total energy than in its individual components, although the
cancellation is incomplete. Post-selection and configuration recovery reduce
the discrepancies in the one- and two-body contributions, but do not
necessarily enhance their cancellation. For configuration recovery, indeed, the
underestimation of the two-body contribution dominates, amplifying the
non-variational bias.

\begin{figure}[h!]
\includegraphics[width=1.0\columnwidth]{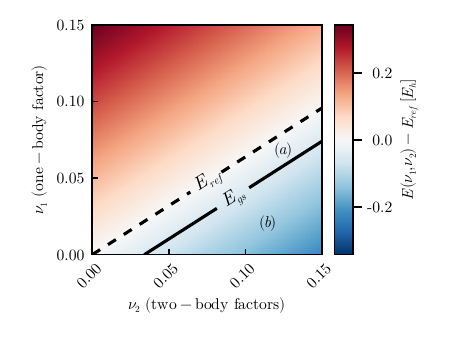}
\caption{
Estimate of the deviation from the RHF reference energy for water under the influence of various fractions of inhomogeneous hardware noise, $\nu_1$ and $\nu_2$, applied to the one- and two-body factorization terms, respectively. The contours where the expectation value equals the reference energy and the true ground-state energy are marked with dashed and solid lines, respectively. Region (a) indicates energies that are below the reference energy but are still variational. Expectation values in region (b) are non-variational.
}
\label{fig:interp}
\end{figure}

\begin{figure}[h!]
\includegraphics[width=0.95\columnwidth]{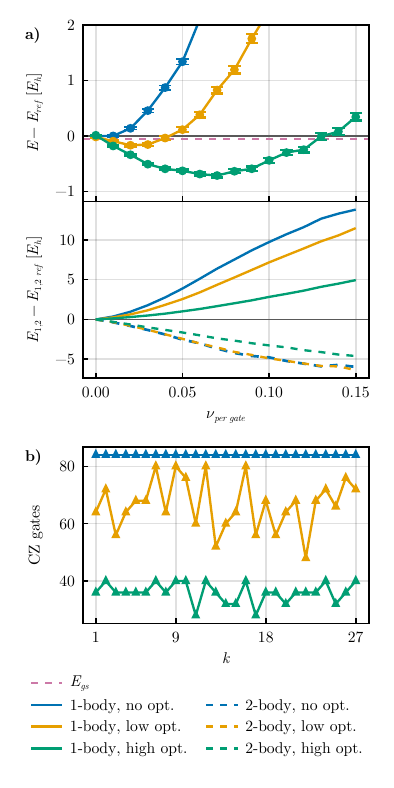}
\caption{
(a) Estimate of the expectation value for water over the RHF state  relative to $\eref$ (top) and contributions to the deviations from $\eref$ (bottom) from one-body (solid) and two-body (dashed) parts of the Hamiltonian, under depolarizing noise of strength $\nu_{\mathrm{per \, gate}}$ applied per two-qubit gate, with post-selection on particle number; the purple dashed line marks $\egs$.
(b) Number of two-qubit CZ gates in the circuit measuring each Hamiltonian term, for three compilation strategies: unoptimized (no optimization, blue), conservatively optimized (removal of two-qubit gates with zero angle, gold), and aggressively optimized (merged diamond-layout circuits, green). Givens rotations are implemented on device using two CZ gates.
}
\label{fig:noise_model}
\end{figure}

\mysection{Illustrative example} We have shown that non-variationality can
occur in QPU calculations either through post-processing, as with water, or
from raw samples, as with [4Fe-4S]. Here we demonstrate that non-variationality
may also occur under low-noise conditions without post-processing.

We do this by interpolating between the noise-free state $\hat \sigma$ and the
states measured under the influence of QPU noise. In the noise-free case,
$\noise{k}{\op{U}_k \op{\rho} \op{U}^\dagger_k} = \op{U}_k \op{\rho}
\op{U}^\dagger_k$. By way of demonstration, we will be varying the degree of
QPU noise for the one-body factorization terms independently of the two-body
factorizations. We define $0 \leq \nu_1 \leq 1$ and $0 \leq \nu_2 \leq 1$. The
state for the first factorization term is then $\hat \sigma_1 (\nu_1) = (1 -
\nu_1) \hat \sigma + \nu_1 \hat \sigma_{1,\text{QPU}}$ and $\hat \sigma_k
(\nu_2) = (1 - \nu_2) \hat \sigma + \nu_2 \hat \sigma_{k,\text{QPU}}$ for
factors $k \geq 2$. The circuit implementations of $\hat U_k$ may be longer or
shorter resulting in different levels of noise contaminating the result. Here
the factorized Hamiltonian for water compiles to 27 circuits with varying
numbers of two-qubit gates, seen in Fig.~\ref{fig:noise_model}b. This
interpolation between $\hat \sigma_k$ and $\hat \sigma_{k,\text{QPU}}$ provides
a controllable approximation to explore these effects with the expectation
value as
\begin{equation}
E(\nu_1,\nu_2) = \trace{\hat h_1 \hat \sigma_1(\nu_1)} + \sum_{k \geq 2} \trace{\hat h_k \hat \sigma_k(\nu_2)} .
\label{eq:E_interp}
\end{equation}
Fig.~\ref{fig:interp} shows the mixed models from Eq.~\eqref{eq:E_interp} for
water relative to the RHF reference energy. For noise-free sampling ($E(0, 0)$)
the expectation value deviates from $\eref$ by $0.00 \pm 0.01$ hartrees with
the uncertainty due to statistical sampling. The expectation value estimated
from QPU samples, $E(1, 1)$, is $0.83 \pm 0.01$ hartrees with a large bias from
hardware noise.

Here we amplify the effect of noise inhomogeneity by fixing $\nu_1 = 0$ thus
sampling the first factorization term from a noise-free distribution. We then
introduce a degree of QPU noise to all other factorization terms to interpolate
between $\nu_2 = 0 \rightarrow 1$. This drives the expectation value below
$\eref$ and then below $\egs$ with a relatively small degree of inhomogeneity
($E(0,0.035) = -0.05 \pm 0.01$ hartrees) with a minimum value of $E(0,1) =
-1.46 \pm 0.01$ hartrees.

As indicated by Eq.~\eqref{eq:bound}, non-variationality depends on both the
degree of noise inhomogeneity and the sign of the bias for each term $E_k =
\trace{\hat h_k \hat \sigma_k}$. If we choose to fix $\nu_2 = 0$ and scan
$\nu_1 = 0 \rightarrow 1$, the deviations from $\eref$ are strictly positive.
Note that in Fig.~\ref{fig:qpu}c, the net raw one-body deviation is positive
while the two-body deviation is negative. If instead we fix $\nu_1 = \nu_2$
(moving along the diagonal), we introduce noise into the measurements of all
Hamiltonian factors, but this noise is nearly homogeneous across terms
resulting in monotonic positive deviation. In Fig.~\ref{fig:interp},
non-variationality is driven by suppressing errors in the one-body factor while
amplifying errors in the two-body factors. Note that this effect is not
universal and may depend on the severity of the noise and the Hamiltonian. For
example, a similar exercise with stilbene would only produce values above $\egs
= -0.253$ hartree because the one-body deviations are positive and the two-body
terms from stilbene only deviate by $-0.179 \pm 0.008$ hartree.

\mysection{Noise-model analysis} To further rationalize the trends in
Fig.~\ref{fig:qpu} and explore their relation to circuit-dependent noise
channels, Fig.~\ref{fig:noise_model} presents an analysis based on a synthetic
noise model. We employ depolarizing noise of tunable strength $\nu_{\mathrm{per
\, gate}}$ applied to each two-qubit gate, and focus on the water molecule as a
representative use case and apply post-selection to the samples. Unoptimized
circuits have identical size for every term of the Hamiltonian, i.e., the trace
in Fig.~\ref{fig:noise_model}b is horizontal, $2M(M-1)=84$; the corresponding
samples yield an $E$ that overestimates $\eref$ and increases monotonically and
rapidly with $\nu_{\mathrm{per \, gate}}$. Equal gate counts do not guarantee
strictly homogeneous noise in the sense of Eq.~\eqref{eq:estimator}, because
local depolarizing noise does not commute with the gates and the gate angles
differ between terms; however, they make the noise approximately homogeneous,
and we use the spread of gate counts as an operative proxy for inhomogeneity.
Conservatively and aggressively optimized circuits have smaller and
term-dependent sizes, i.e., the gold and green traces in
Fig.~\ref{fig:noise_model}b are below the blue trace; the corresponding samples
yield an $E$ that first dips below $\egs$ and then rises, overall exhibiting
smaller absolute deviations from $\eref$. As seen in the lower panel of
Fig.~\ref{fig:noise_model}a, the non-monotonic behavior of $E$ for optimized
circuits stems from negative biases in the two-body contribution that grow more
rapidly at small $\nu_{\mathrm{per \, gate}}$ than the corresponding positive
biases in the one-body contribution. The comparison between the conservatively
and aggressively optimized circuits reveals an interplay between noise strength
and noise inhomogeneity reminiscent of that in Fig.~\ref{fig:interp}. A
non-variational bias is observed when the noise is sufficiently inhomogeneous,
as reflected by the different circuit sizes for different Hamiltonian terms in
Fig.~\ref{fig:noise_model}b, and sufficiently strong to produce a downward bias
but not so strong that the overall upward bias dominates. Conservatively
optimized circuits have larger gate counts than aggressively optimized ones, so
the upward bias of the one-body contribution sets in at smaller
$\nu_{\mathrm{per \, gate}}$: their energy dips only slightly below $\egs$ and
becomes variational again for $\nu_{\mathrm{per \, gate}} \gtrsim 0.04$.
Aggressively optimized circuits, which are shorter, display a deeper and wider
non-variational region, extending up to $\nu_{\mathrm{per \, gate}} \simeq
0.13$. Circuit optimization thus reduces the overall error while, by making the
measurement circuits unequal, opening a window of non-variational behavior.

\mysection{Implications} Expectation-value-based quantum algorithms rely on
approximating stationary points of the energy, particularly minima, through
nonlinear optimization or linear algebra operations (matrix diagonalization or
linear system solutions). These operations assume that an objective function
measured on a QPU provides a meaningful approximation to a variational energy
estimator. In practical calculations, the objective function is measured as a
linear combination of terms, Eq.~\eqref{eq:decomposition}, whose measurement
circuits may differ substantially in size and structure. As a result, the
measured energy need not correspond to the expectation value of $\op{H}$ over a
density operator and can therefore become non-variational.

This study observes that noise inhomogeneity can lead to non-variational biases
in the objective function measured on a quantum device, with implications for
several algorithms (e.g. changing ansatz parameters in VQE or basis vectors in
QSMs may change not only the physical states produced by the QPU, but also the
measurement bias arising from circuit-dependent noise). We further find that
error mitigation can introduce or amplify non-variational biases. Even for
small systems such as water, these biases exceed the millihartree scale needed
for ``chemical accuracy''.

We considered two error-mitigation techniques implemented as classical
post-processing of samples drawn from the QPU, namely post-selection and
configuration recovery. These techniques can improve individual contributions
to the energy estimator while worsening their sum, resulting in energies
substantially below $\egs$ both on QPUs and under controlled synthetic noise.
Configuration recovery was introduced in the context of sample-based methods,
in which QPU samples define a subspace and a linear algebra problem is solved
within that subspace using conventional classical HPC resources, a construction
that restores variationality within the sampled subspace. By contrast, in
expectation-value estimation, samples are used for statistical estimation
without constructing such a variational subspace, making the resulting
estimators more sensitive to errors in the sampled distribution and
configuration recovery less beneficial, at least in its present form. Further
development of configuration recovery may benefit expectation-value-based
methods. For this to happen, our results suggest that configuration recovery
and other error-mitigation techniques should be evaluated not only by their
ability to improve individual energy contributions or reduce the overall energy
error, but also by their ability to preserve or restore variationality.

Our analysis also suggests strategies to control the non-variational bias.
Since the bias of Eq.~\eqref{eq:bound} vanishes for homogeneous noise,
compilation strategies that equalize the noise across measurement circuits,
e.g. by using identical circuit structures and qubit layouts for all terms as
for the unoptimized circuits of Fig.~\ref{fig:noise_model}, restore
variationality, at the cost of a larger upward bias. This points to a tradeoff
between circuit optimization and noise homogeneity that should be taken into
account when compiling measurement circuits: the circuits should be short to
maintain accuracy but uniform enough to maintain a small systematic bias.
Furthermore, since inhomogeneous noise produces measured contributions that are
not reproduced by any density operator, consistency checks such as
$N$-representability conditions on measured reduced density
matrices~\cite{Rubin2018,Smart2019,GoogleHF2020} can serve as diagnostics of
noise inhomogeneity even when $\egs$ is unknown.

\section{Acknowledgments}
This work has been supported by the IBM-University of Chicago Quantum
Collaboration, under agreement number MAS000364, with access to the fleet of
IBM Quantum computers. This work was supported by the U.S. Department of
Energy, Office of Science, National Quantum Information Science Research
Centers and partially by NSF QuBBE Quantum Leap Challenge Institute (NSF
OMA-2121044). The authors thank the Research Computing Center at the University
of Chicago for the computing resources.

\section{Data Availability}

All data generated or analyzed during this study are included in this published
article and the Supplemental Material~\cite{SM}. The code used to generate the
data during the current study is available on GitHub~\cite{nv_expectation}.

\bibliography{main}

\end{document}


\title{Supplemental Material for ``Circuit-dependent noise induces a
non-variational bias \\ in energy estimation on quantum computers''}

\author{Dustin R. Broderick} \affiliation{\uchicago}

\author{Qiaohong Wang} \affiliation{\pritzker}

\author{Kevin J. Sung} \affiliation{\ibmykt}

\author{Gavin O. Jones} \affiliation{\ibmykt}

\author{Yukio Kawashima} \affiliation{\ibmtrl}

\author{Yu-ya Ohnishi} \affiliation{\jsr}

\author{Tanvi Gujarati} \affiliation{\ibmsvl}

\author{Matthew R. Hermes} \affiliation{\uchicago}

\author{Laura Gagliardi} \affiliation{\uchicago} \affiliation{\pritzker}

\author{Mario Motta} \email[Corresponding author: ]{mario.motta@ibm.com}
\affiliation{\ibmykt}

\date{\today}

\vspace{-2em}

\maketitle

\tableofcontents \clearpage

\section{Simulation Details}

\subsection{Double-Factorized Hamiltonians}\label{sec:df_hamiltonians}

Consider the molecular Hamiltonian expressed in second quantization,
\begin{equation}
\hat{H} = E_0 + \sum_{pr,\sigma} h_{pr} \crt{p\sigma}\dst{r\sigma} + \frac{1}{2} \sum_{prqs;\sigma\tau} (pr|qs) \crt{p\sigma} \crt{q\tau}\dst{s\tau} \dst{r\sigma},
\label{eq:second_quant}
\end{equation}
where $E_0$ is the core energy, $h_{pr}$ are the one-body integrals, $(pr|qs)$
are the two-body integrals, and $\crt{p\sigma}$/$\dst{r\sigma}$ are the
fermionic creation/annihilation operators. Factorizing the Hamiltonian allows
it to be expressed in terms of a linear sum of simple orbital rotations and
fermionic number operators~\cite{huggins2021efficient,motta2021low}. In the
context of expectation value estimation, this procedure was previously applied
to VQE by Huggins \etal~\cite{huggins2021efficient}.

For chemical systems, the Hamiltonian is often sparse, allowing for the
four-component terms to be factorized into a compact form either through a
Cholesky factorization, density fitting, or some other factorization technique.
For this work we use Cholesky decomposition. This allows the four-component
integrals to be expressed as
\begin{equation}
(pr|qs) = \sum_\gamma L^\gamma_{pr} L^\gamma_{qs}
\label{eq:factorization}
\end{equation}
where $\gamma$ indexes each term. The expression in Eq.~\eqref{eq:second_quant}
may then be rewritten as
\begin{equation}
\hat{H} = E_0 + \sum_{pr,\sigma} \left[ h_{pr} - \sum_q \frac{(pq|qr)}{2} \right] \crt{p\sigma}\dst{r\sigma} + \frac{1}{2} \sum_\gamma \left[ \sum_{pr;\sigma} L^\gamma_{pr} \crt{p\sigma} \dst{r\sigma} \right]^2 .
\label{eq:factorized}
\end{equation}
Upon diagonalizing each factorization term, the Hamiltonian takes the form
\begin{equation}
\hat{H} = E_0 + \hat{R}_0^\dagger \left[ \sum_{p\sigma} \eta_p \crt{p\sigma} \dst{p\sigma} \right] \hat{R}_0 + \frac{1}{2} \sum_\gamma \hat{R}_\gamma^\dagger \left[ \sum_{p\sigma} \xi_p^\gamma \crt{p\sigma} \dst{p\sigma} \right]^2 \hat{R}_\gamma,
\label{eq:double_fact}
\end{equation}
which expresses factorization in terms of unitary rotations, $R$, the
eigenvalue vectors in the rotated basis, $\eta_p$ and $\xi_p$, and fermionic
number operators, $\crt{p\sigma} \dst{p\sigma}$. Crucially, this allows the
Hamiltonian in Eq.~\eqref{eq:double_fact} to be measured as number-conserving
bitstrings instead of simple hard-to-interpret Pauli strings as is
traditionally done with Eq.~\eqref{eq:second_quant}.

The expectation value of $\hat{H}$ then requires measuring the contribution
from each factorization term
\begin{equation}
\langle \psi | \hat{H} | \psi \rangle = E_0
+ \langle \psi | \hat{R}_0^\dagger \left[ \sum_{p\sigma} \eta_p \hat{n}_{p \sigma} \right] \hat{R}_0 | \psi \rangle
+ \frac{1}{2} \sum_\gamma \langle \psi | \hat{R}_\gamma^\dagger \left[ \sum_{p\sigma} \xi_p^\gamma \hat{n}_{p \sigma} \right]^2 \hat{R}_\gamma | \psi \rangle .
\label{eq:exp_val}
\end{equation}
Measurement involves preparing an ansatz, $| \psi \rangle$, followed by an
orbital rotation (expressed as a sequence of Givens rotations), $\hat{R}$, and
measuring the number operator $ \hat{n}_{p \sigma} = \crt{p\sigma}
\dst{p\sigma}$. We have chosen a number-conserving encoding so measuring
$\hat{n}_{p \sigma}$ is simply a measurement of each qubit in the Z
basis.\cite{jiang2018quantum,zhang2025quantum} This results in a bitstring
$\bts{x}$ which may be interpreted as a Slater determinant. The energetic
contribution of a single measurement $ \bts{x} $ is then
\begin{equation}
f_0(\bts{x}) = \sum_{p\sigma} \eta_p x_{p\sigma}
\label{eq:one_body}
\end{equation}
for the one-body term and
\begin{equation}
f_\gamma(\bts{x}) = \left[ \sum_{p\sigma} \xi_p^\gamma x_{p\sigma} \right]^2
\label{eq:two_body}
\end{equation} for the two-body terms in Eq.~\eqref{eq:exp_val}. Note that by construction,
all $f_\gamma(\bts{x})$ terms are positive, resulting in all negative weight
being concentrated in $f_0(\bts{x})$.

The statistical mean of an ensemble of samples was used to calculate the
contribution of each factorization term as
\begin{equation}
\mu = \frac{1}{N} \sum_{k=1}^N f(\bts{x}_k)
\;,\;
\end{equation}
where $\mu$ is the mean and $N$ is the shot budget for the factorization term.
The variance is calculated as
\begin{equation}
\sigma^2 = \frac{1}{N} \sum_{k=1}^N \left[ f(\bts{x}_k) - \mu \right]^2.
\label{eq:mean}
\end{equation}
Shots were allocated to each factorization term using a Lagrange multiplier
approach to minimize the variance.\cite{romero2019strategies,
crawford2021efficient}

\subsection{Quantum Circuits}\label{sec:ansatze}

The reference state, here the Hartree-Fock (HF) state, was encoded via a
Jordan-Wigner transform onto the quantum processing unit (QPU); this is shown
as the initial X gates in Fig.~\ref{fig:qpu}b in the main text. Following the
ansatz, the unitary rotations $R_{0/\gamma}$ are decomposed into a series of
Givens rotations, one-body excitations in the qubit basis, which are particle
number preserving \cite{ortiz2001quantum, wecker2015solving,
kivlichan2018quantum, jiang2018quantum}. Early algorithms for rotations
produced a ``brickwork'' pattern circuit (as shown with gray and dashed gates
in Fig.~\ref{fig:qpu}b)~\cite{ortiz2001quantum}. Later techniques which
reordered and combined Givens rotations produced equivalent and shorter
circuits in a ``diamond'' pattern (as shown with the gray
gates)~\cite{jiang2018quantum}.

Following circuit preparation, each qubit is measured in the Z basis resulting
in a bitstring $\bts{x}$. The state of each qubit corresponds to the orbital
occupancy of a given spin orbital; however, due to the effects of noise
$\bts{x}$ may have more or fewer occupied orbitals than expected. This can be
corrected through configuration recovery, where the probability of adding an
electron/hole is governed by the expected average orbital occupancy. For this
study, the average occupancy is taken as the diagonal HF one-body reduced
density matrix (1-RDM) rotated on a factorized basis, $ D_{n} = R_n^\dagger
D_{HF} R_n $ where $R_n$ is the orbital rotation for a given factorization term
and $D_{HF}$ is the spin-separated 1-RDM of the HF state.

\ffsim~\cite{sung2026ffsim} was used to build the quantum circuits in
Qiskit~\cite{javadiabhari2024quantum}. The number of shots collected, maximum
two-qubit depth and maximum number of two-qubit gates for each system are
reported in Table~\ref{tab:circuit-summary}. For this work, configuration
recovery was performed using the Fulqrum~\cite{nation2026generalized} package.
All circuits were run with dynamical decoupling enabled. For the statevector
simulator studies, Qiskit Aer was used \cite{javadiabhari2024quantum}. For
hardware and statevector simulator experiments, all circuits were transpiled to
the qubit basis in the Jordan-Wigner representation. Hardware experiments were
carried out on the \device{boston} machine, a Heron r3 superconducting QPU.

\subsection{System Preparation and Computation Methods}

The HF state of three chemical systems is used as our reference state in this
study: water, stilbene, and the \FeS\ cubane cluster. Integrals for water were
produced from a HF calculation using a STO-3G basis set and all 10 electrons
and 7 orbitals were included. Stilbene was simulated in a 6-31G basis set with
the $90^\circ$ geometry, orbitals, and active space being adapted from
Ref.~\onlinecite{pandharkar2022localized}. The final active space of stilbene
was (14e,14o) consisting of $\pi$ and $\pi^*$ orbitals. Finally, the integrals
for \FeS~ were reused from Ref.~\onlinecite{robledo2025chemistry} which used a
TZP-DKH basis set with a (54e,36o) active space consisting of Fe 3d and S 3p
orbitals. For all Hamiltonians, a Cholesky decomposition was performed with an
accuracy tolerance of $10^{-5}$ to ensure that factorization-related error is
negligible.

Reference energies for HF and complete active space configuration interaction
(CASCI) calculations were performed using the PySCF program
\cite{sun2020recent}. Density matrix renormalization group (DMRG) reference
energies for \FeS\ were obtained from Ref.~\onlinecite{sharma2014low}.

\subsection{Post-selection and Configuration Recovery}\label{sec:post-selection}

Conventional sample-based quantum diagonalization (SQD) calculations prepare a
number-conserving ansatz in a Jordan-Wigner representation. In this encoding,
the 0/1 state of a qubit represents an empty/occupied spin orbital. Measuring
all qubits produces a bitstring, $\bts{x}$, where each bit $x_{p\sigma}$
corresponds to a spin orbital $(p\sigma)$. The bitstring $\bts{x}$ may be
interpreted as an electronic configuration.

Sampling from currently available QPUs is subject to a degree of noise. This
manifests as bit flips when measuring bitstrings. If the circuit under
measurement produces bitstrings corresponding to the electronic states with
known particle numbers, simply checking that the Hamming weights (the sum of
bits in $\bts{x}$, $\sum_{p \sigma} x_{p \sigma}$) of the $\alpha$ and $\beta$
parts of a bitstring and comparing them with the expected electron numbers is
an effective method for detecting errors~\cite{kanno2026quantum,
huggins2021efficient}. Simply omitting bitstrings with the wrong particle
symmetry can serve as an error mitigation technique called ``post-selection'';
however, as we shall discuss below, this requires additional sampling to
compensate for the loss of signal~\cite{kanno2026quantum,
huggins2021efficient}.

Configuration recovery is a data-efficient alternative to
post-selection~\cite{robledo2025chemistry}. As with post-selection, comparing
the Hamming weight of each spin sector to the expected electron number reveals
the occurrence of some bit flip errors. Additional electrons or holes are added
probabilistically based on an estimate of the expected
occupancy~\cite{robledo2025chemistry}. Specifically, the probability of adding
an electron/hole is then proportional to the difference between the expected
average occupancy of a spin-orbital and uniform filling (\emph{e.g.} for 5
$\alpha$ electrons in 7 spatial orbitals, the uniform occupancy is $5/7$). The
complete details of this algorithm can be found in
Ref.~\onlinecite{robledo2025chemistry}. This algorithm ensures that all
bitstrings sampled have the correct particle number. We note that neither
post-selection nor configuration recovery can detect or mitigate errors that do
not result in incorrect particle number, \textit{e.g.}, errors manifesting in
spurious electronic excitations.

\subsection{The Effects of Error Mitigation}\label{sec:noise}

Profiling the effectiveness of configuration recovery for large systems under
noisy conditions is accomplished by introducing synthetic noise which is both
tunable and scalable. Here we use a masking-style noise model where each bit in
a bitstring is replaced with a uniformly random bit with some probability $k$.
In the $k=0$ regime, the bitstrings are noise-free and in the $k=1$ regime, the
bitstrings are random allowing us to test both noise-free and maximally mixed
states. This noise is similar to modeling readout noise with $ P(0|1) = P(1 |
0) = 0.5 $. This masking noise model allows for the quality of individual
bitstrings to decay with increased $k$. Because this noise model may be applied
\emph{post hoc} without a statevector simulator, it can scale to study large
systems including the \FeS\ system. In the limit of $k=1$, post-selection
selects ``valid random bitstrings'' which are randomly generated but have the
correct particle number purely by chance. These strings occur at a rate of
2.7\%, 6.1\%, 0.0019\% for water, stilbene, and \FeS, respectively.

\begin{figure}[h!]
\centering
\includegraphics{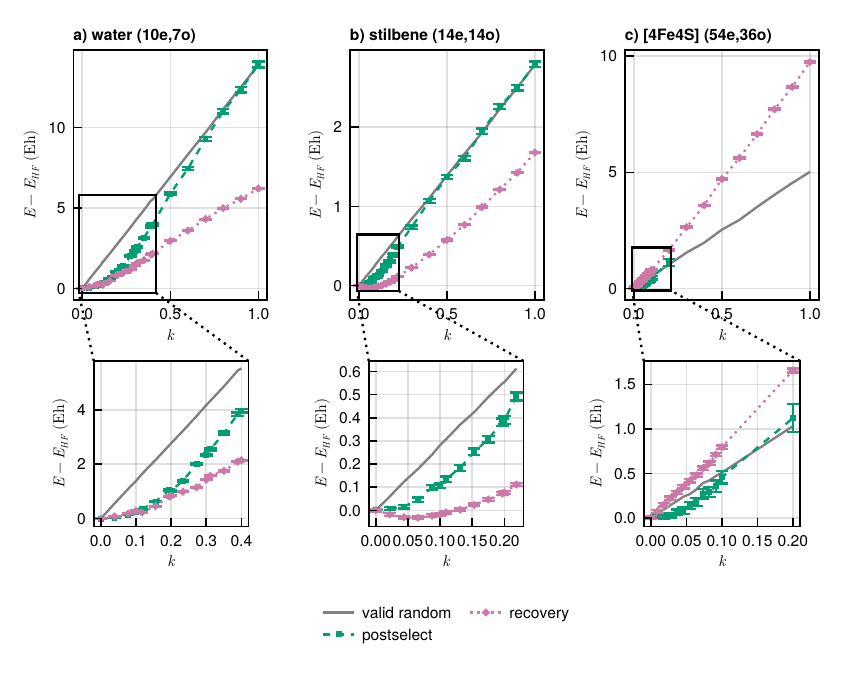}
\caption{Deviations between the expectation value of the Hamiltonian over the HF circuit and the reference HF energy in the presence of model noise for (a) water, (b) stilbene, and (c) \FeS. The deviation for noiseless samples with a fraction $k$ of random-valid noise is shown in gray.  The results for post-selection and configuration recovery corrections are shown in dotted green and dashed pink, respectively. Error bars indicate one standard deviation.}
\label{fig:models}
\end{figure}

Expectation values measured under model noise are plotted in
Fig.~\ref{fig:models} for water, stilbene, and \FeS\ for the HF state. Applying
post-selection to the raw bitstrings provides a net error reduction for low
noise levels; however, as system size increases, the post-selected expectation
value approaches the random-valid limit more quickly. This is not unexpected as
the bitstrings, $\bts{x}$, grow longer with system size and under our masking
noise model have a higher probability of being corrupted as the string length
increases.

\begin{figure}[!h]
\centering
\includegraphics{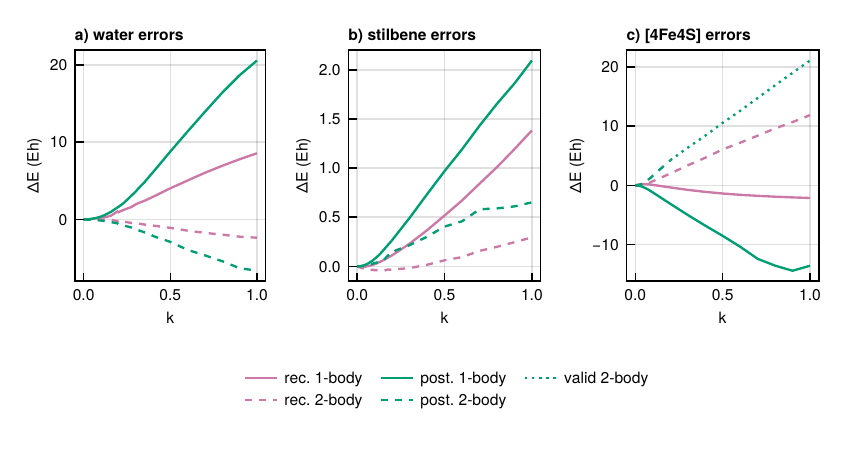}
\caption{Deviations in the one-body contributions (solid line) and the net two-body contributions (dashed and dotted lines) for post-selection (green) and configuration recovery (pink) for water (a), stilbene (b), and \FeS\ (c). Post-selection on the \FeS\ system lacked sufficient data to compute two-body contributions above $k=0.15$, so random valid data was plotted as a reference (dotted line).\label{fig:corrections}}
\end{figure}

For the smaller water and stilbene systems, configuration recovery outperforms
post-selection for all noise levels. The opposite trend is observed with
[4Fe-4S]. We rationalize this by comparing the Hamiltonian one- and two-body
factor contributions to the error in Fig.~\ref{fig:corrections}. For all
systems, configuration recovery reduces the overall term error with respect to
post-selection. We propose that this reduction in error is due to configuration
recovery's ability to reconstruct the average orbital occupancies of a
bitstring ensemble. In the case of [4Fe-4S], configuration recovery
significantly reduces the error from the one-body contribution while only
modestly improving the errors in the two-body contributions. This imbalance
results in a loss of error cancellation, leading to the poor performance of
configuration recovery seen in Fig.~\ref{fig:models}.

\clearpage
\section{Figures}

\clearpage
\section{Tables}

\begin{table}[htbp]
\centering
\begin{tabular}{l
S[table-format=2.0]
S[table-format=7.0]
S[table-format=2.0]
S[table-format=4.0]}
\toprule
{System}   & {$n_q$} & {$n_{\mathrm{shots}}$} & \multicolumn{1}{c}{\makecell{max 2-qubit\\depth}} & \multicolumn{1}{c}{\makecell{max 2-qubit\\gates}} \\
\midrule
water      & 14      & 1008216                & 12                                                & 40                                                \\
stilbene   & 28      & 1033717                & 27                                                & 198                                               \\
{[4Fe-4S]} & 72      & 4194515                & 70                                                & 972                                               \\
\bottomrule
\end{tabular}
\caption{Maximum two-qubit circuit depth and operator count across all rotation
indices, per system.}
\label{tab:circuit-summary}
\end{table}

\clearpage \bibliography{main}